\documentclass[sigconf, nonacm]{acmart}

\usepackage{graphicx}
\usepackage{preprint-header}
\usepackage{booktabs}
\usepackage{amsmath}
\usepackage{algorithm}
\usepackage{algpseudocode}
\usepackage{enumitem}
\algrenewcommand\algorithmicrequire{\textbf{Input:}}
\algrenewcommand\algorithmicensure{\textbf{Output:}}
\algrenewcommand\algorithmicindent{0.8em}

\begin{document}

\title{Plasmod: An Agent-Native Database for Event-Derived Memory, State, and Evidence}

\author{%
    Zhenke Duan$^{1}$ \quad
    Yongsheng Yang$^{1,2}$ \quad
    Bo Hu$^{1,3}$ \quad
    Fanghen Li$^{1,4}$ \quad
    Xiaochuan Ding$^{1,5}$ \\ 
    Qianlong Xia$^{1}$ \quad
    Furui Shen$^{1}$ \quad
   Jianbin Qin$^{2}$ \quad
   Huiju Wang$^{4}$ \quad
   Xinyuan Song$^{6}$ \quad
    Hanwen Ning$^{4,1}$ 
}

\affiliation{%
    \institution{%
        $^{1}$ CodeSoul-co \quad
        $^{2}$ Shenzhen University\\
        $^{3}$ University of Electronic Science
        and Technology of China\\
        $^{4}$ Zhongnan University of
        Economics and Law\\
        $^{5}$ University of Science and
        Technology of China\\
        $^{6}$ The Chinese University of Hong Kong
    }
    \country{}
}

\email{duanzhenke@code-soul.com}

\renewcommand{\shortauthors}{Duan et al.}








\begin{abstract}
Long-running AI agents continuously generate observations, tool results, state updates, artifacts, memories, and inter-agent messages. Reusing this information requires not only semantic retrieval but also object identity, causal provenance, temporal validity, and access scope. Existing agent-memory systems often rely on relational databases, vector databases, or hybrid storage architectures to manage structured state, retain historical information, and support semantic search. Although these technologies provide transactional processing, structured queries, and efficient candidate retrieval, managing evolving state, cross-object relationships, causal provenance, and evidence reconstruction often requires application-level coordination. This fragmentation increases coordination and consistency costs, complicating reliable state-aware retrieval.

We present \textbf{Plasmod}, an agent-native database that manages evolving execution contexts as persistent database state. Plasmod records runtime activities as causally linked events and materializes them into typed canonical objects, including memories, agent states, and artifacts, with explicit relations and versions. Retrieval indexes are maintained as derived projections of authoritative canonical state. Four coordinated execution chains support ingestion, memory evolution, query and evidence construction, and multi-agent collaboration. Queries hydrate retrieved candidates into canonical objects and assemble version, relation, provenance, and policy context into evidence-bearing results. Together, these mechanisms enable efficient, traceable, and governed access to evolving agent state while reducing application-level coordination.

We evaluate Plasmod on retrieval performance, heterogeneous object ingestion, freshness under mixed-write workloads, visibility modes, dynamic state maintenance, event-log reconstruction, and component ablations. Results show competitive retrieval performance, efficient heterogeneous ingestion, and accurate dynamic state access. Ablations further establish the distinct roles of typed materialization, event-log replay, evidence construction, access governance, and tiered storage.
Open-sourced project is available at https://github.com/CodeSoul-co/Plasmod.

\end{abstract}

\maketitle
\pagestyle{plain}


\section{Introduction}
\label{sec:introduction}

Large language model agents can operate as long-running,
tool-using systems rather than isolated prompt--response
functions~\cite{yao2022react,packer2023memgpt}.
During a single task, an agent may observe user input, call tools,
receive external results, update a plan, create artifacts, revise
task state, reflect on prior steps~\cite{shinn2023reflexion}, and
communicate with other agents~\cite{wu2023autogen}.
These operations form a closed loop: new observations change the state
from which later retrieval and reasoning are performed, while the
resulting actions create new observations and memories~\cite{park2023generative}.
The database substrate beneath such an agent must therefore manage
heterogeneous, causally related, and evolving execution context
rather than a static document collection.

This distinction exposes a mismatch between agent workloads and the
dominant vector-centric memory abstraction. Vector databases provide
efficient similarity search~\cite{wang2021milvus,guo2022manu}
and are an essential retrieval component,
but an agent's runtime state contains semantics that are not captured
by a vector row alone. An observation is not interchangeable with a
state checkpoint; a tool result is not the same object as an artifact
derived from it; a current state is not identical to an earlier
version; and a retrieved memory is useful only under the scope and
policy in which it is valid. When these distinctions are maintained
only in application code, agent systems commonly rely on separate
logs, state stores, vector indexes, traces, and access-control
metadata, making it difficult to consistently resolve current state,
track provenance, and enforce query visibility.

Relational databases provide transactions, integrity constraints,
and declarative queries, making them suitable for managing structured
agent state. However, a conventional relational schema does not
itself define the lifecycle of agent execution context. Although
events, objects, temporal histories~\cite{snodgrass1985taxonomy}, and
provenance~\cite{whyandwhere} can be represented in
relational tables, their event-driven derivation, version resolution,
retrieval-index maintenance, and evidence reconstruction still
require coordinated operations across schemas and processing stages.
The challenge is therefore not whether relational databases can
store agent data, but how to provide unified data and operational
semantics for its continuous evolution, retrieval, and governance.

A natural alternative is to combine specialized components:
a relational database for structured state, a vector database for
semantic retrieval, an event log for replay, and graph or object
storage for relationships and artifacts. For example, Zep maintains
a temporal knowledge graph of facts extracted from conversations
and business data~\cite{rasmussen2025zep}. Such a hybrid architecture
can provide the required individual capabilities, but combining
storage technologies does not automatically establish unified
database semantics. The same logical object may be represented
across multiple stores with different update, visibility, and
recovery behavior. Maintaining consistent identities and versions,
coordinating derived representations, and reconstructing supporting
evidence consequently require cross-component coordination.
The fundamental challenge is to establish a shared model governing
how agent data is derived, maintained, retrieved, and accessed.

To address these challenges, we present \textbf{Plasmod}, an agent-native
database that manages evolving agent execution context and
long-term memory through an event-derived canonical data model.
In this model, agent activities are recorded as causally linked
events, from which persistent database state is materialized.
The canonical state consists of typed objects---including
\emph{Memory}, \emph{AgentState}, and \emph{Artifact}---together
with retained events, typed relations, object versions, and
governance metadata. Each object has a stable identity and
explicit semantics: memories preserve recallable information,
agent states represent evolving runtime conditions, and artifacts
capture produced or referenced resources. Relations connect
objects to their sources and to one another, while versions
preserve their temporal evolution and distinguish current state
from historical records. These relations address a familiar provenance
question: which source data contributed to a result~\cite{whyandwhere}
Governance metadata specifies ownership,
visibility, and lifecycle conditions. Together, these elements
provide a unified logical representation of what an agent
remembers, what state it maintains, how that state was produced,
and under what conditions it may be used.

Building on this data model, Plasmod provides a unified agent-native
database architecture for persistent state management, retrieval,
and evidence construction. Its central design is a dual-plane
separation between authoritative canonical state and derived
retrieval projections. An append-only event backbone preserves
causal history, while canonical storage maintains typed objects,
relations, and versions. Vector, lexical, and other retrieval
indexes are maintained as derived views rather than independent
sources of truth. As in materialized view maintenance, changes to
base data determine which derived results need updating~\cite{gupta1993maintaining,ahmad2012dbtoaster}.
This separation allows retrieval structures
to be updated or rebuilt without redefining object identity
or state semantics. On reads, Plasmod first retrieves relevant
candidates from these projections, then resolves their identifiers
against canonical state through hydration. An evidence assembly
process further incorporates relevant relations, versions,
provenance, governance context, and execution traces, producing
evidence-bearing query results rather than isolated similarity
matches.

To support continuous agent execution, Plasmod coordinates database
operations through four execution chains: ingest, memory lifecycle,
query and evidence, and collaboration. These chains share the same
canonical state and database mechanisms. Ingest derives typed state
from events; lifecycle operations maintain and evolve memories;
query processing retrieves and constructs contextual evidence;
and collaboration supports governed state sharing across agent
and session scopes. Sharing mutable objects raises a consistency
question also studied in Zanzibar~\cite{pang2019zanzibar}: which
permissions apply when an object and its access policy both change?
A common runtime coordinates their execution,
while explicit visibility modes, lifecycle and access policies,
and event-log-based reconstruction support asynchronous updates,
state governance, and recovery. Thus, Plasmod integrates
heterogeneous agent data and operations within a shared database
runtime rather than requiring agent applications to coordinate
separate persistence mechanisms.

Plasmod provides a common database substrate
on which agent-generated events, memories, states, and artifacts
can be persistently managed, evolved, retrieved, and governed.
We evaluate its retrieval performance, heterogeneous object
ingestion, freshness under mixed writes, visibility modes,
dynamic state maintenance, recovery, and component-level
contributions. The results demonstrate that the proposed
agent-native data management mechanisms can coexist with
efficient retrieval while supporting capabilities beyond
flat memory records.
Our contributions are as follows:
\begin{itemize}[label=\textbullet, labelindent=0pt, leftmargin=*, labelsep=0.3em]

\item \textbf{An event-derived, agent-native data model.}
    We introduce a unified canonical representation of agent
    execution context, consisting of typed objects, retained
    causal events, relations, versions, and governance metadata.
    The model explicitly captures object identity, causal
    provenance, temporal evolution, lifecycle, and access scope,
    distinguishing current runtime state from historical
    observations and retrieval records.

\item \textbf{A unified database architecture for evolving
    agent state.}
    We design a dual-plane architecture that separates authoritative
    canonical state from derived retrieval projections.
    Event-driven materialization, version management, projection
    maintenance, visibility tracking, and event-log reconstruction
    provide shared database mechanisms for continuously evolving
    agent data.

\item \textbf{Coordinated execution and evidence-bearing
    query processing.}
    We develop four execution chains for ingest, memory evolution,
    query and evidence construction, and multi-agent collaboration.
    The query path combines candidate retrieval, canonical hydration,
    governance checks, and evidence assembly to return structured
    results with object, relation, version, provenance, and
    execution context.

\item \textbf{System implementation and empirical evaluation.}
    We implement Plasmod and evaluate retrieval efficiency and
    recall, heterogeneous object ingestion, mixed-write freshness,
    visibility behavior, dynamic state access, and event-log
    reconstruction. Ablations examine the contributions
    and costs of canonical materialization, evidence construction,
    governance, and tiered storage.

\end{itemize}


\section{Agent Memory as Database State}
\label{sec:memory-as-state}

\subsection{The Agent Memory Closed Loop}

Agent memory participates in a feedback loop rather than a one-shot lookup.
At time $t$, an agent observes an input, retrieves prior context, reasons over
the current task state, performs an action, and may reflect on the outcome.
The action and reflection create new events, which in turn update the state
available to subsequent queries. A useful abstraction is
\begin{equation}
    (\mathcal{D}_t,x_t)
    \xrightarrow{\mathrm{Query}} Q_t
    \xrightarrow{\mathrm{Act}} A_t
    \xrightarrow{\mathrm{Emit}} e_{t+1}
    \xrightarrow{\mathrm{Materialize}} \mathcal{D}_{t+1},
\end{equation}
where $x_t$ is the current input, $\mathcal{D}_t$ is the persistent
database state, $Q_t$ denotes the retrieved context and evidence,
$A_t$ is the agent's action, and $e_{t+1}$ represents the resulting
event or events. The transition is logical: event persistence,
materialization, and query visibility may occur at different times.
The critical observation is that $\mathcal{D}_t$ is not merely a bag
of past utterances. It contains heterogeneous state produced by
earlier execution.

For example, a tool-result event may simultaneously create recallable memory,
update a task state, produce an artifact, and establish relations to the tool
call and the session in which it occurred. A later query about the current
status of the task may require the latest state, the artifact, and the source
event that supports them. Similarity search can help identify candidates,
but it does not by itself establish which candidate is current, how it was
produced, or whether it is visible to the requesting agent.

\subsection{Why Vector-Centric Memory Is Insufficient}

A vector-centric memory stack can be abstracted as
\begin{equation}
    x \xrightarrow{f} z \xrightarrow{\mathrm{index}} I,
\end{equation}
where $x$ is a text record, $f$ is an embedding function, and $I$ is a search
index. A query $q$ returns a ranked set of records from $I$. This abstraction
is powerful for semantic recall, but the indexed record alone does not
define the state semantics required by agent execution. Even when retrieval
records carry metadata, similarity ranking does not determine which object
version is current, how an object was derived, or whether it is valid
within a particular access scope.

Agent workloads therefore require an explicit logical state model.
Let $\mathcal{E}$ denote runtime events and let $\mathcal{D}$ denote
canonical database state. Plasmod uses a materialization function
\begin{equation}
    \mu(e)\rightarrow(O_e,G_e,V_e),
    \label{eq:event-materialization}
\end{equation}
where $O_e$ is the set of typed objects derived or updated by event $e$,
$G_e$ is the set of relations introduced or updated by the event, and
$V_e$ is the set of associated object-version records. This notation
summarizes the derived changes; materialization operates against the
existing canonical state. Retrieval structures are maintained as
projections of that state:
\begin{equation}
    R = \pi_R(\mathcal{D}),
    \label{eq:retrieval-projection}
\end{equation}
where $R$ is optimized for search but is not itself the authoritative state.
This separation allows retrieval indexes to be rebuilt, replaced, or
updated independently without changing canonical object identity,
versioning, or lifecycle semantics.

\subsection{Design Requirements}

The closed-loop execution of long-running agents introduces data
management requirements beyond semantic retrieval. The following six
requirements arise from multi-step execution, evolving task state,
retrieval, collaboration, and failure recovery.

\textbf{R1: Causal Ingest.}
Consider a research agent that searches for information, invokes
multiple tools, and synthesizes their outputs into a report. The
resulting conclusions may depend on intermediate tool results
originating from different execution steps. Retaining only the final
report or extracted memories makes it difficult to trace a conclusion
to its supporting observations and upstream operations.
The database must therefore preserve a durable, ordered event history
with explicit causal references before deriving memories, states, or
artifacts, enabling provenance tracking, reconstruction, and failure
repair.

\textbf{R2: Typed Canonical State.}
Consider a coding agent that executes tests, updates task progress,
and produces modified source files and test reports. Tool outputs,
current task state, and generated artifacts have different meanings and
support different query operations. When asked whether a task is
complete, the agent needs the current task state rather than a
semantically similar historical execution record. The database must
therefore represent events, memories, states, and artifacts as distinct
typed canonical objects, with explicit relations and version records
capturing their structural and temporal semantics.

\textbf{R3: Separation of Authority and Acceleration.}
As an agent accumulates experience and updates its task state, retrieval
indexes must evolve alongside the underlying data. Index rebuilding,
cache eviction, or delayed index updates may temporarily leave search
representations out of sync with canonical state. If the retrieval
index also serves as the sole source of truth, maintaining or replacing
the index becomes entangled with preserving logical state. The database
must therefore maintain authoritative object identity, versions, and
lifecycle state independently of search-oriented representations,
allowing retrieval indexes to be updated, rebuilt, or replaced without
changing the underlying logical state.

\textbf{R4: Evidence-Bearing Reads.}
When a research agent is asked to justify a recommendation, or a coding
agent must explain why a task failed, a similarity-ranked memory alone
may not provide sufficient context. The agent may also need the source
events, relevant tool results, object versions, and relations that
support or contradict the retrieved information. The database must
therefore reconnect retrieved candidates to canonical objects and
assemble relevant relational, temporal, and provenance context under
applicable access policies, so that results can be inspected with
their origins, versions, and conditions of use.

\textbf{R5: Explicit Lifecycle and Scope.}
In a multi-agent software workflow, different agents may
maintain private working memories, task plans, and execution states
while sharing selected project knowledge and artifacts. Session-specific
observations should not automatically become team-wide knowledge, and
user-private information should not be exposed to unrelated agents.
Meanwhile, memories may need to be reinforced, compressed, archived,
reactivated, or quarantined as the task evolves. The database must
therefore manage object ownership, visibility, sharing permissions,
and lifecycle transitions explicitly, allowing different memory
policies to operate over a common canonical representation.

\textbf{R6: Observable Consistency and Repair.}
Suppose an agent receives a tool result that updates task state and
immediately queries that state to determine its next action. Event
acceptance, canonical materialization, retrieval-index updates, and
query visibility may complete at different times. A successful write
acknowledgement alone does not establish that the updated state is
already observable by a subsequent query. Similarly, a service failure
may leave derived representations incomplete or inconsistent.
The database must therefore distinguish write acceptance, canonical
state commitment, and query visibility, provide explicit visibility
semantics, and support event-log reconstruction or reconciliation when
derived state diverges.

\section{Agent-Native Data and Memory Model}
\label{sec:data-model}

The data model is the primary abstraction that distinguishes Plasmod from a
flat memory collection. It separates raw causal events from derived database
state and makes heterogeneous entities produced by agent execution explicitly
queryable. The extended schema groups fields by semantic role---identity,
actor, time, object, causality, access, materialization, retrieval, payload,
observability, and extensions---rather than collapsing them into an
undifferentiated metadata map. Supplementary Section~\ref*{app:extended-schema} provides
the complete schema, field definitions, materialization mappings, and
invariants.

\begin{figure}[t]
    \centering
    \includegraphics[width=\columnwidth,pagebox=cropbox]{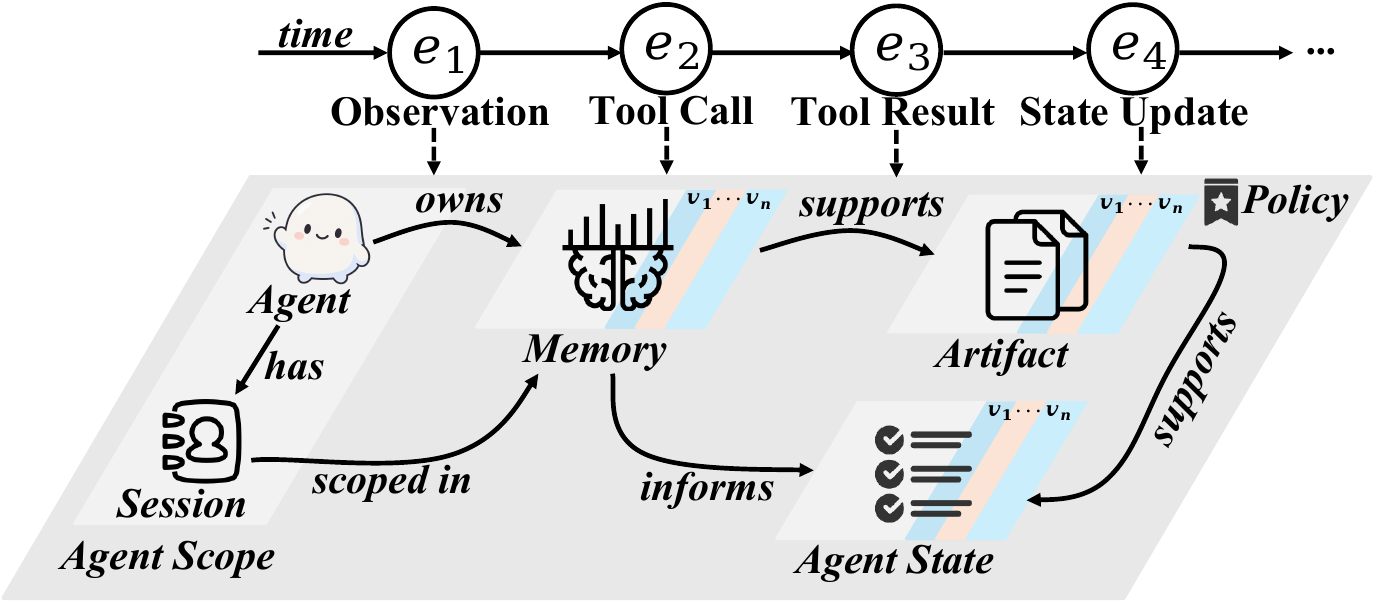}
    \caption{Agent-native data model: causal events anchor typed, versioned
    objects linked by relations and governed within agent scopes.}
    \label{fig:agent-native-data-model}
\end{figure}

Figure~\ref{fig:agent-native-data-model} illustrates how causal events
anchor a graph of memories, artifacts, and agent state within agent and
session scopes. Typed relations connect these objects, version histories
preserve their evolution, and policies govern their use. These properties
belong to canonical state, independently of how objects are indexed for
retrieval.

\subsection{Events as Causal Inputs}

An event describes a runtime occurrence rather than a memory record.
We represent an event as
\begin{equation}
    e=(id,a,s,t,\tau,p,c,\sigma),
\end{equation}
where $id$ is the event identifier, $a$ identifies the producing agent,
$s$ its session or task scope, $t$ the event timestamp, $\tau$ the event
type, $p$ the payload, $c$ the causal references, and $\sigma$ the
visibility or sharing scope. Events may represent observations, messages,
tool calls, tool results, state changes, artifact creation, relation
changes, or explicit memory operations.

Event timestamps, logical order, WAL positions, ingest times, and
first-visible times are recorded separately. The event timestamp may be
physical or logical, while explicit causal references capture event
dependencies independently of operational visibility delays.
Events remain as causal anchors after objects are derived from them.
A later state, artifact, or memory can therefore be traced to its source
events without relying on retrieval indexes.

\subsection{Typed Canonical Objects}

Let $\mathcal{E}$ denote the retained event history and
$\mathcal{E}_{\mathrm{obj}}$ its queryable event-object representation.
The canonical object set is
\begin{equation}
    \mathcal{O}
    =\mathcal{M}\cup\mathcal{S}\cup\mathcal{A}
    \cup\mathcal{E}_{\mathrm{obj}},
\end{equation}
where $\mathcal{M}$ denotes memories, $\mathcal{S}$ agent states,
$\mathcal{A}$ artifacts, and $\mathcal{E}_{\mathrm{obj}}$ retained event
objects backed by $\mathcal{E}$. The extended schema uses \emph{AgentState} as the unified
state type. Its subtypes cover task state, tool feedback, skills, beliefs,
plans, budgets, and other evolving agent conditions without introducing
additional top-level object types.

A \emph{Memory} is a recall-oriented object derived from one or more events.
An \emph{AgentState} represents the current or checkpointed condition of an
agent, session, plan, or task. An \emph{Artifact} represents an external
or produced resource, such as a tool output, file, or generated object.
Canonical objects carry stable identities, scope information, version
references, lifecycle state, and provenance links. Relations and
ObjectVersion records provide structural and temporal semantics, while
policy and sharing records govern access. Evidence packages are assembled
from this canonical context during query processing. 

Materialization applies type-sensitive rules to normalized events,
creating or updating canonical objects, relations, and versions against
existing database state. A state-update event supplies a key and value
for AgentState, while a tool result may also produce memories, artifacts,
relations, and version records. For applicable events without an explicit
state key, materialization advances the scoped last-memory checkpoint,
as specified in Supplementary Section~\ref*{app:extended-schema}.

\subsection{Canonical Object Graph}

Typed relations connect canonical objects and scope references into a
graph. Let $\mathcal{K}$ denote logical reference nodes for agents and
sessions. We define
\begin{equation}
    \mathcal{G}=(\mathcal{O}\cup\mathcal{K},\mathcal{R}),
\end{equation}
where $\mathcal{R}$ is the set of typed relations. Scope-reference nodes
do not introduce additional top-level canonical object types.
Relations may encode derivation, production, session membership, ownership,
support, contradiction, reference, causation, or sharing. A retrieved
memory can therefore be linked to its source event, affected state,
associated artifact, and relevant agent or session.

The graph is grounded in explicit causal and provenance references rather
than reconstructed solely from retrieval similarity. Causal references
describe why objects and relations exist, while access policies govern
who may use them, visibility and consistency constraints govern when
they may be observed, and lifecycle metadata governs their validity.
A shared agent service can map users to distinct logical owner/requester
identities, with tenant, workspace, agent, and session fields qualifying
state keys. Object visibility governs access to private and shared
memory across concurrent contexts.

\subsection{Versioning and Temporal State}

Agent objects evolve over time. For an object $o$, Plasmod represents
a sequence of versions $o^{(1)},o^{(2)},\ldots,o^{(n)}$, and a state-changing event may induce a transition
\begin{equation}
    e_t:o^{(i)}\rightarrow o^{(i+1)}.
\end{equation}
An event may induce such transitions for multiple objects, each retaining
its own stable identity across versions.
Version records link mutations to the resulting object states, while
event references preserve their causal origins. The object descriptor
identifies the current version and lifecycle state. Earlier versions may
remain retrievable, but current-state queries resolve the canonical
current version rather than relying on retrieval ranking.

Canonical derivation and search projection remain separate even when
the same event affects both. Materialization descriptors specify the
canonical changes to be produced, whereas retrieval descriptors specify
how selected content is exposed to search.

\subsection{Memory Lifecycle State}

Canonical memory is evolving state rather than immutable storage.
Plasmod models lifecycle management as
\begin{equation}
L_\theta(o,t,c)\rightarrow(o',\Delta),
\label{eq:memory-lifecycle}
\end{equation}
where $L_\theta$ is a lifecycle policy, $o$ the current object,
$t$ time, $c$ the runtime and policy context, $o'$ the resulting
object, and $\Delta$ the resulting state or metadata changes.
Lifecycle operations include recall, reinforcement, decay,
compression, summarization, archival, reactivation, quarantine,
and deletion. Recall may be read-only or trigger a state update
through usage or reinforcement signals. Different memory algorithms
operate through a common lifecycle interface over canonical objects.

\textbf{Schema extensions and invariants.}
Beyond the core object model, the extended schema organizes three
additional categories of information. Typed payloads represent text
and structured data or references for states, tools, artifacts,
relations, and embeddings. Observability fields record write,
materialization, and first-visible times, while extension hooks
support new materializers, indexes, query operators, policies,
evidence operations, and execution chains. Benchmark oracles and
expected outcomes are excluded from runtime records to separate
evaluation information from database state.
The schema maintains three key invariants: causal event information
is distinguished from operational timestamps; canonical state
remains authoritative independently of retrieval projections;
and AgentState provides a unified type for evolving state subtypes.

\section{Plasmod Architecture}
\label{sec:architecture}

\begin{figure*}[t]
    \centering
    \includegraphics[width=0.9\textwidth,pagebox=cropbox]{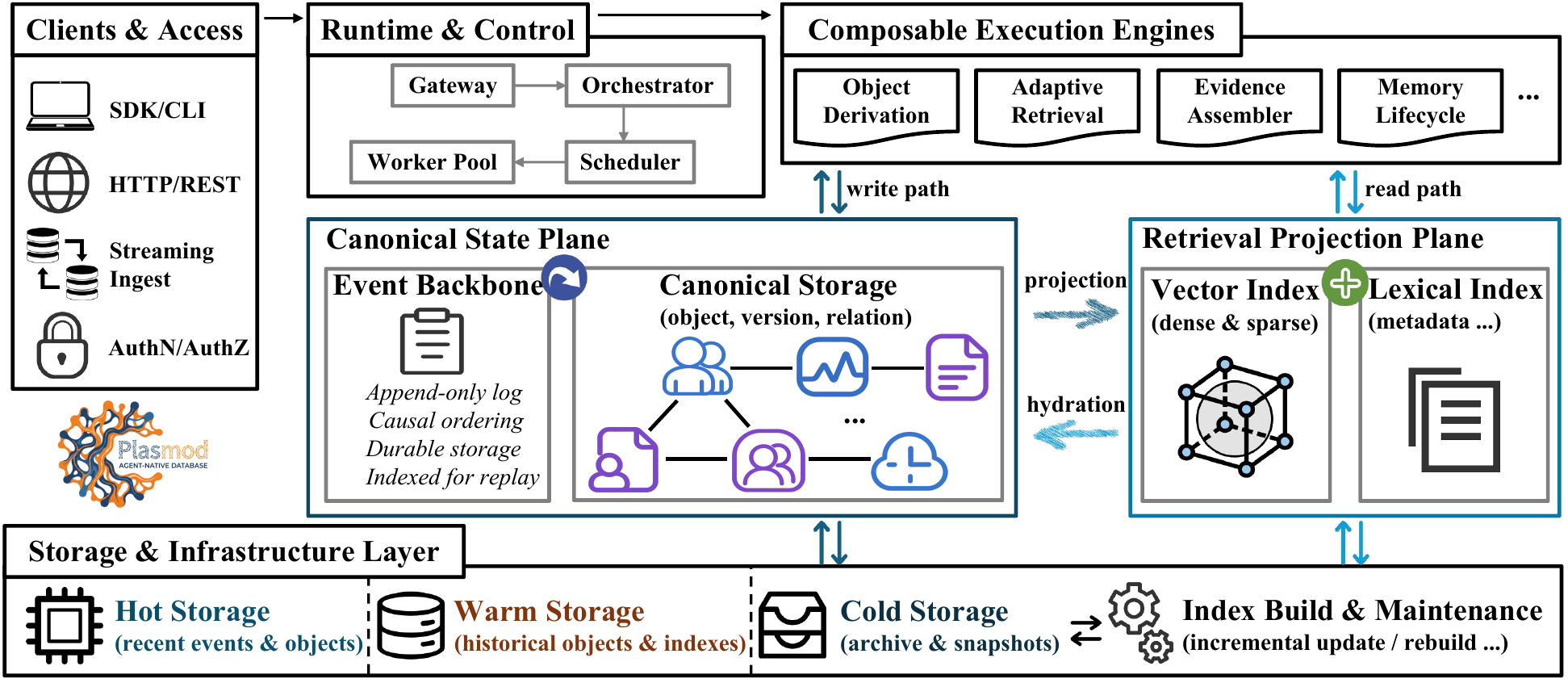}
    \caption{Architecture: runtime-coordinated engines connect
    authoritative canonical state with derived retrieval projections.}
    \label{fig:system-architecture}
\end{figure*}

Plasmod realizes the agent-native data model through a layered architecture
in which a shared runtime coordinates event processing, canonical state
maintenance, retrieval, evidence construction, and lifecycle operations.
Figure~\ref{fig:system-architecture} shows how client requests pass through
the runtime and control layer to composable execution engines. The canonical
state plane maintains event history and typed object state, while the
retrieval projection plane provides derived search views. Both planes rely
on the underlying storage tiers and index maintenance infrastructure.

\subsection{Layered System Architecture}

\begin{figure}[t]
    \centering
    \includegraphics[width=\columnwidth]
        {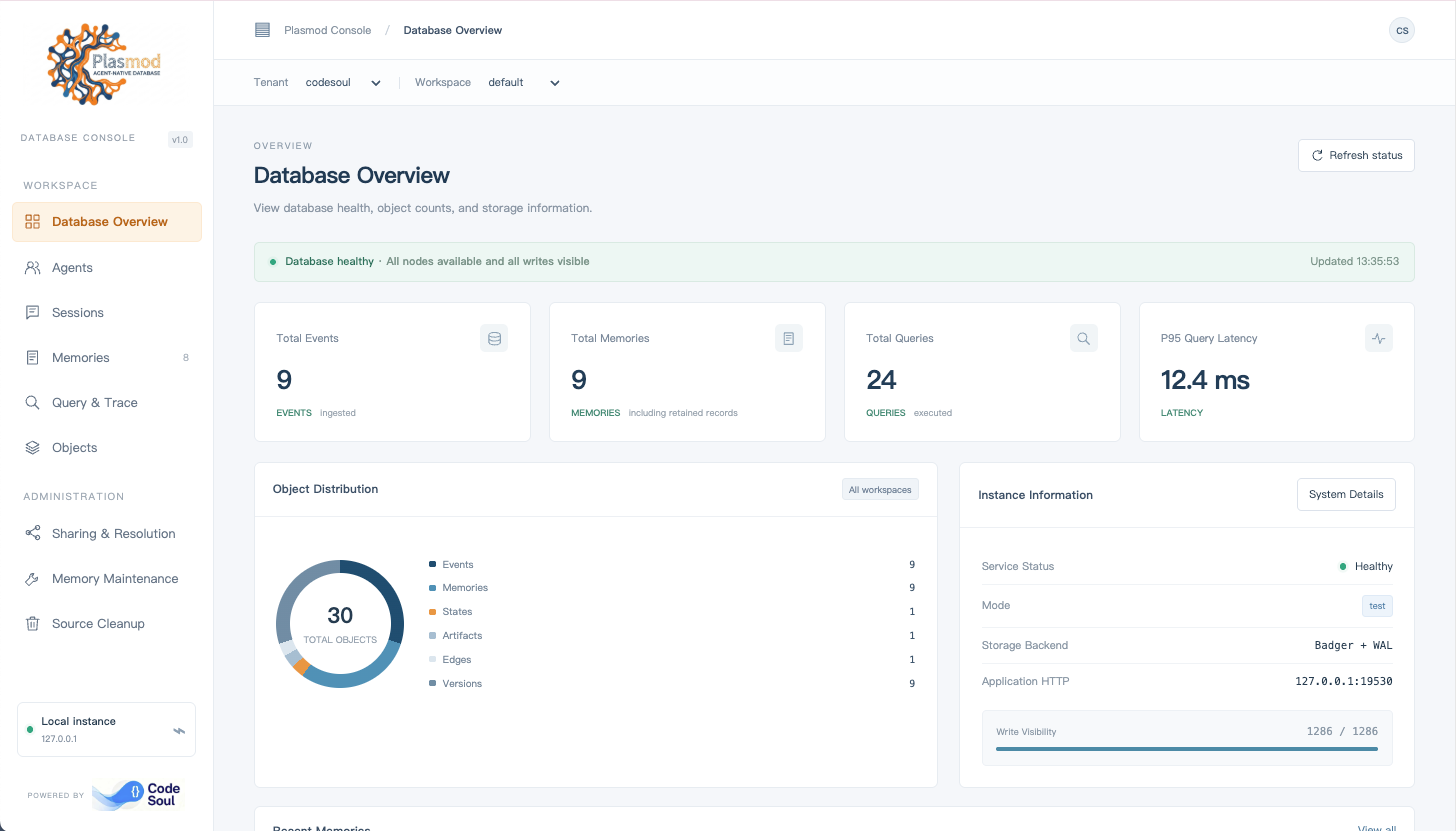}
    \caption{Database overview showing object counts, instance status,
    and write visibility.}
    \Description{Database Overview showing a health banner, summary cards,
    an object type breakdown, and information about the active instance.}
    \label{fig:console-overview}
\end{figure}

\textbf{Clients and access.}
Agents, applications, and internal services submit events, queries, lifecycle
operations, and collaboration requests through SDK/CLI interfaces, HTTP/REST
endpoints, and streaming ingestion. The access layer handles authentication
and entry-point authorization, establishing the requester identity and scope
for downstream object-level checks. Plasmod also provides a web-based console
for managing a database instance and interacting with its data.
Figure~\ref{fig:console-overview} shows the database overview, and
Supplementary Section~\ref*{app:console} shows additional console views.

\textbf{Runtime and control layer.}
The runtime identifies operation types, selects execution processes, tracks
dependencies, and coordinates the required workers and resources. The gateway
receives and routes requests, the orchestrator coordinates execution, the
scheduler manages dispatch and ordering, and the worker pool executes
assigned operations. The control layer also manages visibility requirements,
retries, and recovery actions.

\textbf{Composable execution engines.}
The execution engine layer provides reusable capabilities, including object
derivation, adaptive retrieval, evidence assembly, and memory lifecycle
management. These engines operate over shared canonical state and retrieval
projections, allowing different execution processes to reuse common
database mechanisms.

\textbf{Canonical state plane.}
The canonical state plane consists of the event backbone and canonical
storage. The event backbone maintains a durable, append-only event history
with ordered log positions and explicit causal references, supporting replay
and reconstruction. Canonical storage maintains typed objects, their versions,
and relations. Together, these components preserve authoritative event history
and logical state independently of retrieval indexes.

\textbf{Retrieval projection plane.}
The retrieval projection plane maintains search-oriented representations
derived from canonical objects, including vector indexes for dense and sparse
retrieval and lexical indexes for text- and metadata-oriented search.
These indexes generate retrieval candidates without defining authoritative
object identity, versions, or lifecycle state.

\textbf{Storage and infrastructure layer.}
The storage and infrastructure layer supports both data planes through hot,
warm, and cold storage, together with index build and maintenance.
Hot storage caches recent or frequently accessed objects; warm storage
supports online canonical data and indexes; and cold storage retains
archived objects and snapshots. Index maintenance supports incremental
updates and rebuilding as canonical state evolves. Physical placement
and index maintenance affect access cost without changing logical
object identity.

Governance, reconciliation, and observability provide cross-cutting services,
while execution engines may operate across both data planes.
Supplementary Section~\ref*{app:engine-architecture} provides the complete engine
decomposition, including responsibilities, inputs, outputs, process roles,
and implementation-grounded pseudocode.

\subsection{Canonical State and Retrieval Projection}
\label{sec:dual-plane}

The central architectural choice in Plasmod is the separation of authoritative
canonical state from retrieval projections. We model the canonical database as
\begin{equation}
    \mathcal{D}=(\mathcal{O},\mathcal{E},\mathcal{G},\mathcal{V},\mathcal{P}),
\end{equation}
where $\mathcal{O}$ is the typed object set, $\mathcal{E}$ the retained event
history, $\mathcal{G}$ the relation graph, $\mathcal{V}$ object-version records,
and $\mathcal{P}$ governance and lifecycle metadata. Queryable event objects
in $\mathcal{O}$ refer to the retained history $\mathcal{E}$ rather than
constituting a separate authoritative event log.

The canonical plane maintains object identity, content, scope, provenance
links, versions, and lifecycle state. The retrieval plane provides derived
search views using lexical, dense, or sparse indexes. These projections may
carry retrieval-specific metadata and are associated with canonical objects
through stable identifiers. Their physical placement is managed independently
of canonical object semantics.

Read execution consists of two distinct operations. Candidate generation
searches the maintained retrieval projections:
\begin{equation}
    C_q = \mathrm{Retrieve}(q,R),
\end{equation}
where $R$ denotes the retrieval projections and $C_q$ the ranked candidates.
Hydration then resolves their identifiers against canonical state, which implies that
\begin{equation}
    O_q = \mathrm{Hydrate}(C_q,\mathcal{D}),
\end{equation}
where $O_q$ denotes the resolved canonical objects. Hydration recovers object
and version context, while governance and lifecycle checks determine which
results are admissible under the requested visibility and access constraints.

This separation allows indexes to be rebuilt or asynchronously updated
without changing canonical identity. However, hydration can validate
retrieved candidates but cannot discover objects not yet included in the
retrieval projections. Query freshness therefore also depends on projection
progress and the selected visibility mode.

\subsection{Runtime and Process Coordination}

An admitted operation is represented abstractly as
\begin{equation}
    T=(\mathrm{type},\mathrm{input},\mathrm{scope},\mathrm{constraints}).
\end{equation}
The runtime maps $T$ to a primary execution process---ingest, memory lifecycle,
query/evidence, or collaboration---and may schedule dependent operations
across processes. Each process consists of ordered database operations
over the same canonical state and retrieval projections. This organization
makes execution dependencies explicit while reusing governance, evidence,
and tiering mechanisms.

The runtime activates process stages according to the operation type and
requested semantics. A query may use a reduced retrieval mode without
full evidence expansion or proceed through hydration and evidence assembly
for an evidence-bearing response. All externally returned results remain
subject to applicable visibility and access constraints.

\subsection{Scheduling and Visibility Coordination}

Multiple process instances may execute concurrently. Plasmod schedules
operations according to process dependencies, visibility requirements,
resource availability, and priority. At a high level, the scheduler maps
an admitted task to a process and resource assignment with ordering
constraints:
\begin{equation}
    S(T) \rightarrow (C,\rho,\delta),
\end{equation}
where $C$ is the selected primary process, $\rho$ the resource assignment,
and $\delta$ the ordering and dependency constraints. Priority queues
dispatch typed process instances to workers, while scope-sharded projection
queues organize per-scope updates. The visibility tracker records projection
progress and the readable WAL frontier. Queue ordering within a scope does
not by itself establish causal ordering across scopes.

\section{Execution Processes}
\label{sec:execution-processes}

Plasmod organizes agent-state operations into four logical execution
chains: ingest, query and evidence, memory lifecycle, and collaboration.
Each chain has a primary role but may trigger dependent operations in
other chains. Supplementary Section~\ref*{app:execution-details} provides the detailed
stages, triggers, and scheduling relationships.

\begin{figure}[t]
    \centering
    \includegraphics[width=\columnwidth,pagebox=cropbox]{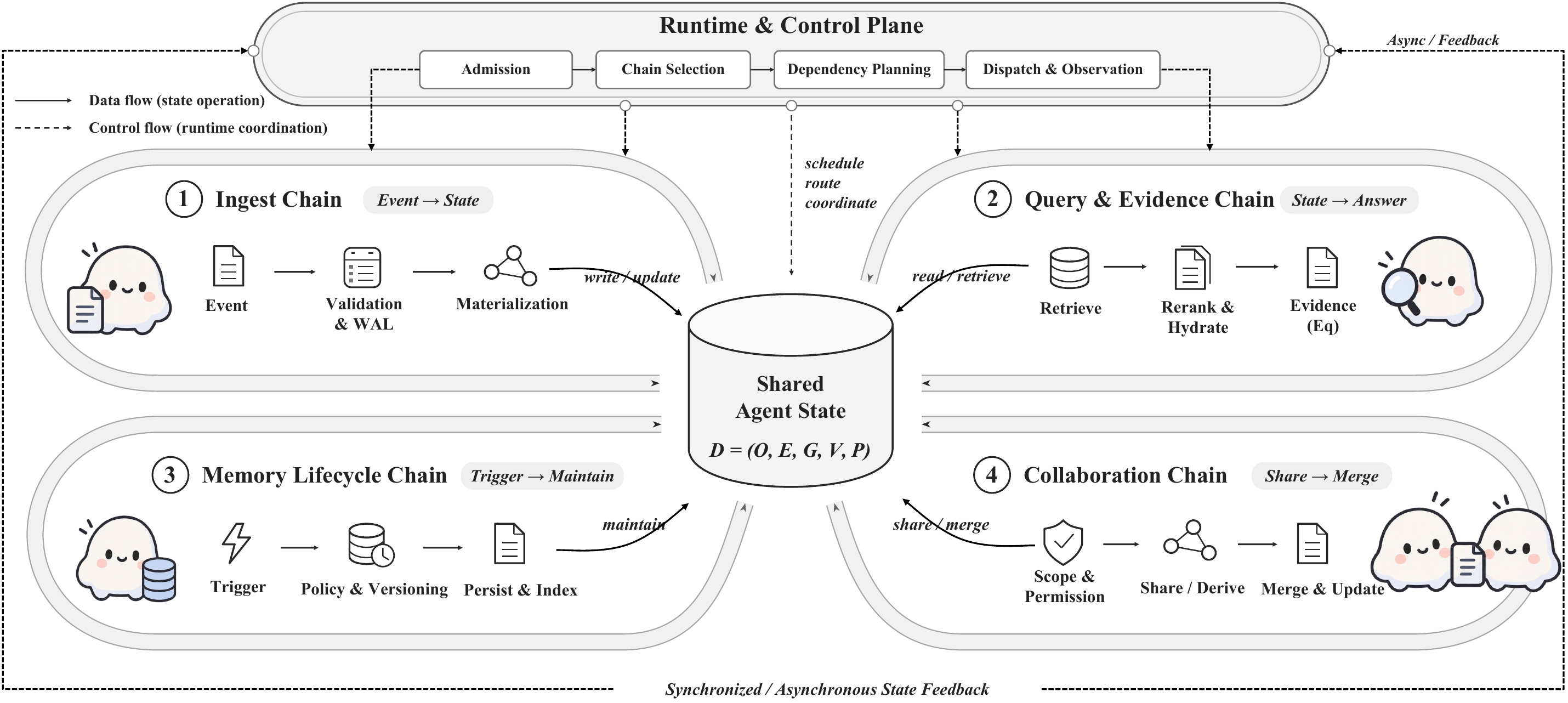}
    \caption{Four execution chains share canonical state under runtime
    coordination, with explicit data flow and control feedback.}
    \label{fig:runtime-execution-chains}
\end{figure}

Figure~\ref{fig:runtime-execution-chains} shows how these chains share
the same canonical database $\mathcal{D}$. Ingest derives state from
events, query execution retrieves and contextualizes it, lifecycle
operations maintain it, and collaboration shares or merges it across
scopes. Solid arrows represent state operations, while dashed arrows
indicate runtime coordination and feedback. Admission, chain selection,
dependency planning, and dispatch coordinate their execution.

\subsection{Ingest Chain}
\label{sec:ingest-chain}

The ingest chain turns a causal event into queryable database state.
An event $e$ is appended to the event history $\mathcal{E}$, and its
materialized changes, derived by $\mu(e)$, are committed to canonical
state $\mathcal{D}$. The corresponding retrieval projection $R$ is
then updated, potentially asynchronously, while canonical state remains
authoritative. Additional maintenance, such as lifecycle dispatch,
may follow.

The stages establish distinct boundaries for event acceptance, canonical
commitment, and query visibility. An event may be logged before its derived state becomes visible, and canonical objects may exist before their retrieval projections are updated. These boundaries support write-to-visible latency measurement and event-log reconstruction.

\subsection{Query and Evidence Chain}
\label{sec:query-chain}

The query-and-evidence chain retrieves candidates and resolves them
against canonical state to construct evidence-bearing results:
\begin{equation}
    q \rightarrow C_q \rightarrow O_q \rightarrow E_q,
\end{equation}
where $C_q$ is the ranked candidate set, $O_q$ the hydrated canonical
objects, and $E_q$ the structured evidence result.
Candidate generation may combine lexical, dense, sparse, and tier-aware
retrieval. Hydration recovers object content, scope, lifecycle state,
and version information. Governance and lifecycle checks filter inadmissible candidates, while evidence assembly adds policy-filtered graph context, provenance, versions, and execution traces.
The result is a structured evidence package rather than an isolated
ranked list.

\subsection{Memory Lifecycle Chain}
\label{sec:lifecycle-chain}

The memory-lifecycle chain manages memory access and evolution through
explicit lifecycle policies. Triggers such as recall, decay,
reinforcement, compression, archival, or governance actions first
identify the canonical memory and its current version. When a policy
changes state, Plasmod persists the resulting object or metadata
changes, records applicable versions, updates affected projections,
and preserves audit and governance context. Read-only recall does not
require a state transition.

This process separates lifecycle policy from storage mechanics.
Memory algorithms determine semantic transitions, while the database
maintains object identity, versioning, relations, visibility, and
physical placement. Different lifecycle strategies can therefore
operate over the same memory substrate.

\subsection{Collaboration Chain}
\label{sec:collaboration-chain}

The collaboration chain supports governed state sharing across agent
and session scopes. Operations include exposing, deriving, merging,
linking, handing off, aggregating, or revoking access to objects.
The process resolves source and destination scopes, checks sharing
and governance constraints, and performs the required object or
relation changes while preserving provenance and audit context.
These operations maintain existing object identities where applicable
or record explicit derivation links for newly created objects,
enabling multi-agent collaboration over shared canonical state.

\section{Event-to-Evidence Transformation}
\label{sec:core-mechanisms}

\begin{figure}[t]
    \centering
    \includegraphics[width=\columnwidth,pagebox=cropbox]{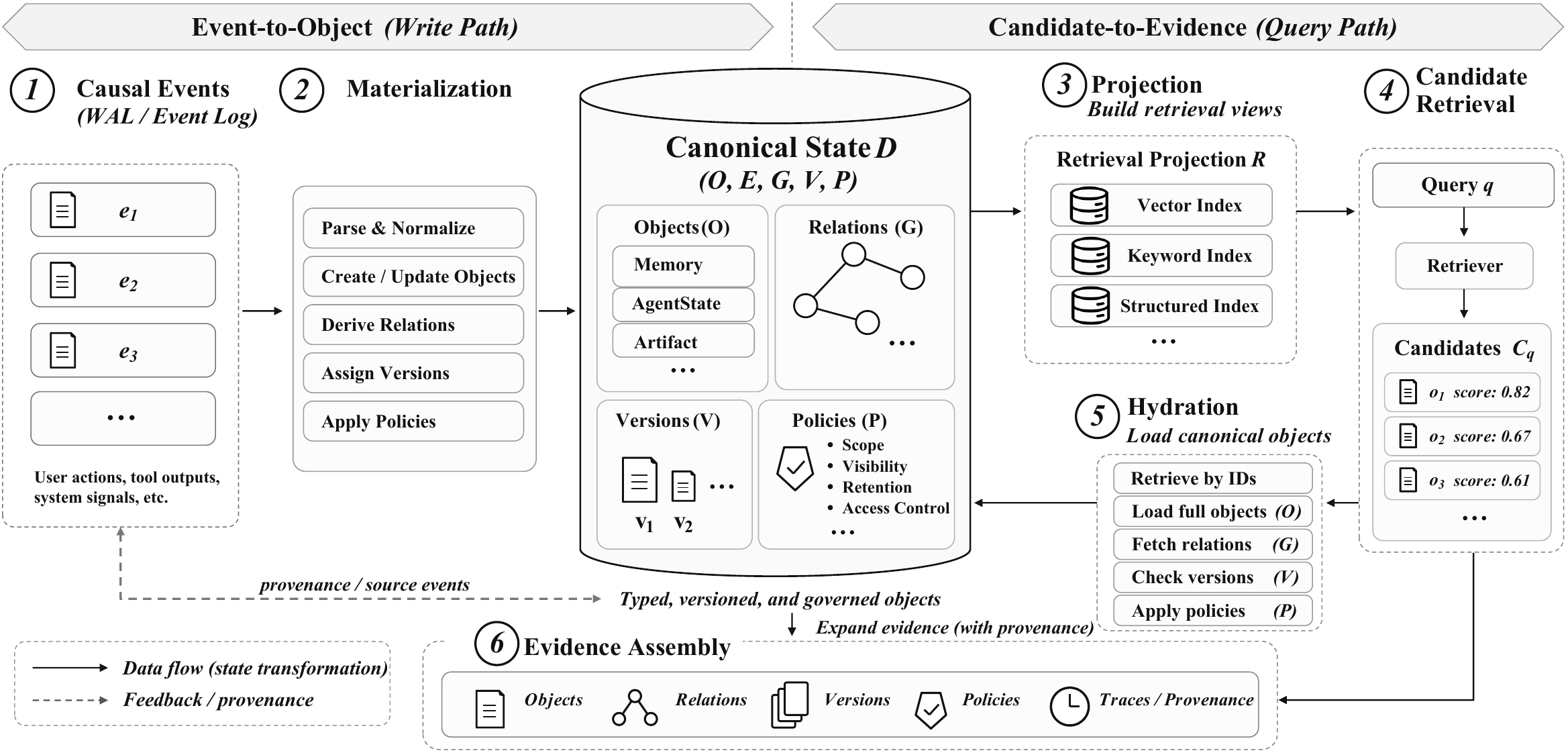}
    \caption{Event-to-evidence transformation: materialize canonical state,
    retrieve and hydrate candidates, then assemble provenance-linked evidence.}
    \label{fig:event-to-evidence}
\end{figure}

The central mechanism connecting the execution chains is an event-to-evidence
transformation: writes establish typed, versioned canonical state, and reads
recover that state to contextualize retrieved candidates.
Figure~\ref{fig:event-to-evidence} illustrates six connected stages:
causal event logging, object materialization, retrieval projection, candidate
retrieval, canonical hydration, and evidence assembly. The write path derives
canonical state and maintains search-oriented projections, while the query
path retrieves candidates, resolves their canonical context, and assembles
provenance-linked evidence. Projections are maintained as derived database
views rather than rebuilt for each query. Retrieval scores rank candidates,
while canonical state supplies their version, provenance, and policy context.

The following subsections describe these stages and the lifecycle and
maintenance mechanisms that coordinate them.

\subsection{Event-to-Object Derivation and Coordination}

The write path begins with causal event logging and continues through typed
object materialization. The \emph{Execution Coordination Engine} validates
admission, appends the event to the WAL, and schedules materialization and
retrieval projection under the selected visibility mode.

The \emph{Object Derivation Engine} normalizes recorded events and applies
the type-sensitive materialization function defined in
Eq.~\eqref{eq:event-materialization} against existing canonical state.
Depending on the event type, it creates or updates canonical objects,
relations, and version records, incorporates applicable policy context,
and commits the resulting changes.
Canonical mutations are committed before their search representations are
propagated to retrieval projections. The visibility tracker records
completion, retries, and the readable WAL frontier. Strict writes wait for
projection completion, while bounded-staleness and eventual writes acknowledge
WAL acceptance, with subsequent visibility tracked separately.

\subsection{Dual-Plane Retrieval and Hydration}

Candidate generation is handled by the \emph{Adaptive Retrieval Engine},
which may combine dense and sparse vector retrieval, keyword search, and
structured or graph-aware access paths. The engine routes queries according
to request type, memory type, freshness, cost, and latency constraints,
and fuses the resulting candidate lists. Retrieval projections return
object identifiers and ranking metadata rather than authoritative objects.
The logical data dependency is
\begin{equation}
    \mathcal{D}\xrightarrow{\pi_R}R
    \xrightarrow{\mathrm{Retrieve}}C_q
    \xrightarrow{\mathrm{Hydrate}}O_q\subseteq\mathcal{O},
\end{equation}
where $R$ is the maintained search projection, $C_q$ the ranked candidate
set for query $q$, and $O_q$ the canonical objects resolved through hydration.
Projection maintenance does not execute on every query. This separation
allows ranking strategies, index families, and physical tiers to evolve
without changing canonical object identity, versions, or lifecycle state.

\subsection{Evidence Construction}

Retrieved candidates are resolved against canonical state before evidence
assembly. Hydration recovers object and version context, while governance
and lifecycle checks determine which results are admissible.
The \emph{Evidence Assembly Engine} combines these objects with selected
graph relations, versions, provenance, policy annotations, and execution
traces. The resulting evidence package is represented as
\begin{equation}
    E_q=(O_q^{\mathrm{adm}},G_q,V_q,P_q,T_q),
\end{equation}
where $O_q^{\mathrm{adm}}\subseteq O_q$ contains the admissible hydrated objects,
$G_q$ the selected admissible relations, $V_q$ the associated version
context, $P_q$ provenance and governance annotations, and $T_q$ a
structured trace of retrieval, hydration, and evidence expansion.

Evidence assembly traverses relevant relations and resolves supporting
events and versions, subject to applicable access policies. These components
can be evaluated separately to distinguish the contributions of provenance,
graph expansion, and execution tracing from vector-only retrieval.

\subsection{Memory Evolution and Canonical Graph Maintenance}

Long-running agent memory changes over time. The \emph{Memory Evolution Engine}
operates over canonical memory objects through lifecycle operations such as
activation, reinforcement, weakening, compression, archival, reactivation,
quarantine, and deletion. Following the lifecycle model in
Eq.~\eqref{eq:memory-lifecycle}, the engine applies policies using signals
such as usage, elapsed time, importance, cost, TTL, and runtime context.
State-changing operations update canonical state, while read-only recall
need not trigger a state transition. The lifecycle interface remains
independent of any particular memory algorithm.

State-changing operations are maintained through the
\emph{Canonical Object Graph Engine}, which manages typed objects,
relations, and versions as connected logical state. Besides object and
relation mutations, it supports object lookup, relation traversal,
subgraph extraction, and consistency checks. Auxiliary indexes over
identity, type, time, version, and relation fields support canonical
access, while vector and lexical indexes remain retrieval projections.

\subsection{Tiering, Recovery, Governance, and Scheduling}

Physical placement is handled by the \emph{Tiered Storage Engine}. Warm
canonical insertion promotes memories to the hot cache according to salience.
Activation checks hot, warm, and then cold storage; a cold hit restores the
warm object and populates the hot cache. Archival moves the object and
available embedding to cold storage, evicting hot and warm copies without
changing its canonical identity. The query runtime refreshes retrieval
for selected reactivated memories.

The \emph{Reconciliation Manager} reconstructs derived state using retained
events and canonical records. WAL replay pauses concurrent online projection
and applies entries at their original log sequence numbers (LSNs). The
visibility tracker reconciles completed projections with the readable WAL
frontier. Depending on the recovery mode, Plasmod rebuilds canonical state
alone or both canonical and retrieval state. Startup recovery resumes from
the saved visibility checkpoint, while embedding reindexing regenerates
search records from canonical memories.

The \emph{Memory Governance Engine} evaluates operations against canonical
visibility, ownership, explicit grants, and sharing contracts. Given a
requester $u$, target object $o$, action $a$, and context $c$, it produces
\begin{equation}
    P(u,o,a,c)\rightarrow(d,r),\qquad
    d\in\{\mathrm{allow},\mathrm{deny}\},
\end{equation}
where $r$ records the decision reason. Query access checks the mutation
LSN against the readable watermark and evaluates tenant, ownership,
contract, grant, and visibility rules. Lifecycle and evidence filtering
apply these constraints to returned objects and their contextual evidence.

Finally, the \emph{Chain Scheduler} dispatches typed process instances
through bounded priority queues and a worker pool. Queue capacity provides
backpressure, while execution counters track dispatch activity.

\section{Experimental Evaluation}
\label{sec:evaluation}

We evaluate Plasmod's retrieval performance and agent-native database
behavior through heterogeneous ingestion, mixed-write freshness, visibility
modes, dynamic state maintenance, and component ablations. System-A through
System-D denote database baselines, and System-E a native search library;
Supplementary Section~\ref*{app:baseline-designs} explains their anonymization and
configurations. Agent-native workloads use normalized framework-execution
records, with their construction described in
Supplementary Section~\ref*{app:dataset-construction}. We first examine retrieval
performance before evaluating the mechanisms for evolving agent state.


\subsection{Retrieval Performance}
\label{sec:retrieval-performance}

We assess the retrieval data plane using multiple index families on NFCorpus
and Recall@10--throughput frontiers on DEEP-10M. We also examine a
batch-oriented query optimization for agent and multi-agent workloads.

\textbf{NFCorpus.}
We compare Plasmod with System-A through System-D on NFCorpus, evaluating
IVF-FLAT, IVF-PQ, IVF-SQ8, and HNSW where supported. We report index
construction cost, batch and serial throughput, recall, query latency,
and memory consumption.
Table~\ref{tab:nfcorpus} shows that Plasmod achieves particularly high
batch throughput across the tested index families, with competitive latency
and memory use. Several baselines attain higher recall, especially in some
IVF configurations. These results therefore illustrate quality--efficiency
trade-offs at the measured operating points rather than strictly
recall-matched comparisons.

\begin{table*}[t]
\centering
\caption{
Real-system comparison on NFCorpus.
Higher recall and QPS are better; lower latency and memory are better.
}
\label{tab:nfcorpus}
\scriptsize
\resizebox{0.95\textwidth}{!}{
\begin{tabular}{llrrrrrrrrrr}
\toprule
System &
Index &
Build (ms) &
Batch (ms) &
Batch QPS &
Serial QPS &
Recall &
Mean (ms) &
p50 &
p95 &
p99 &
Memory (MB) \\
\midrule

System-D & IVF-FLAT &
11779.67 & 559.09 & 5789.77 & 1100.69 &
0.9990 & 1.56 & 0.77 & 1.79 & 2.12 & 958.87 \\

System-B & IVF-FLAT &
199.40 & 15582.96 & 207.73 & 230.67 &
0.9995 & 4.66 & 4.32 & 4.58 & 5.08 & 231.75 \\

Plasmod & IVF-FLAT &
1343.51 & 46.70 & 69320.44 & 4551.67 &
0.9496 & 0.28 & 0.21 & 0.25 & 0.39 & 211.02 \\

\midrule

System-D & IVF-PQ &
11791.11 & 446.81 & 7244.64 & 871.17 &
0.9990 & 1.84 & 1.05 & 2.06 & 2.40 & 1072.27 \\

System-B & IVF-PQ &
722.40 & 15460.97 & 209.37 & 237.17 &
0.6997 & 4.47 & 4.20 & 4.49 & 4.72 & 274.80 \\

Plasmod & IVF-PQ &
2650.67 & 106.35 & 30435.81 & 2005.86 &
0.9106 & 2.74 & 2.44 & 2.74 & 3.03 & 252.79 \\

\midrule

System-D & IVF-SQ8 &
11725.30 & 459.20 & 7049.20 & 1018.01 &
0.9990 & 1.70 & 0.85 & 1.95 & 2.31 & 1040.71 \\

System-B & IVF-SQ8 &
87.56 & 16192.76 & 199.90 & 232.38 &
0.9879 & 4.46 & 4.30 & 4.45 & 4.63 & 349.58 \\

Plasmod & IVF-SQ8 &
1156.76 & 46.12 & 70190.93 & 4295.54 &
0.9461 & 0.28 & 0.23 & 0.26 & 0.36 & 209.23 \\

\midrule

System-C & HNSW &
623.76 & 507.60 & 6377.10 & 559.20 &
0.9993 & 2.08 & 1.90 & 2.10 & 2.25 & 141.98 \\

System-D & HNSW &
11773.54 & 447.81 & 7228.54 & 837.61 &
0.9990 & 1.74 & 1.10 & 1.98 & 2.15 & 1094.36 \\

System-B & HNSW &
1493.11 & 15380.86 & 210.46 & 231.39 &
0.7480 & 4.55 & 4.29 & 4.61 & 4.76 & 342.69 \\

System-A & HNSW &
343.09 & 1049.81 & 3083.42 & 1834.29 &
0.9868 & 0.59 & 0.54 & 0.60 & 0.64 & 267.58 \\

Plasmod & HNSW &
1219.54 & 41.94 & 77179.98 & 5707.08 &
0.9816 & 0.21 & 0.17 & 0.19 & 0.26 & 206.33 \\

\bottomrule
\end{tabular}
}
\end{table*}

\begin{figure}[h]
    \centering
    \includegraphics[width=0.9\columnwidth]{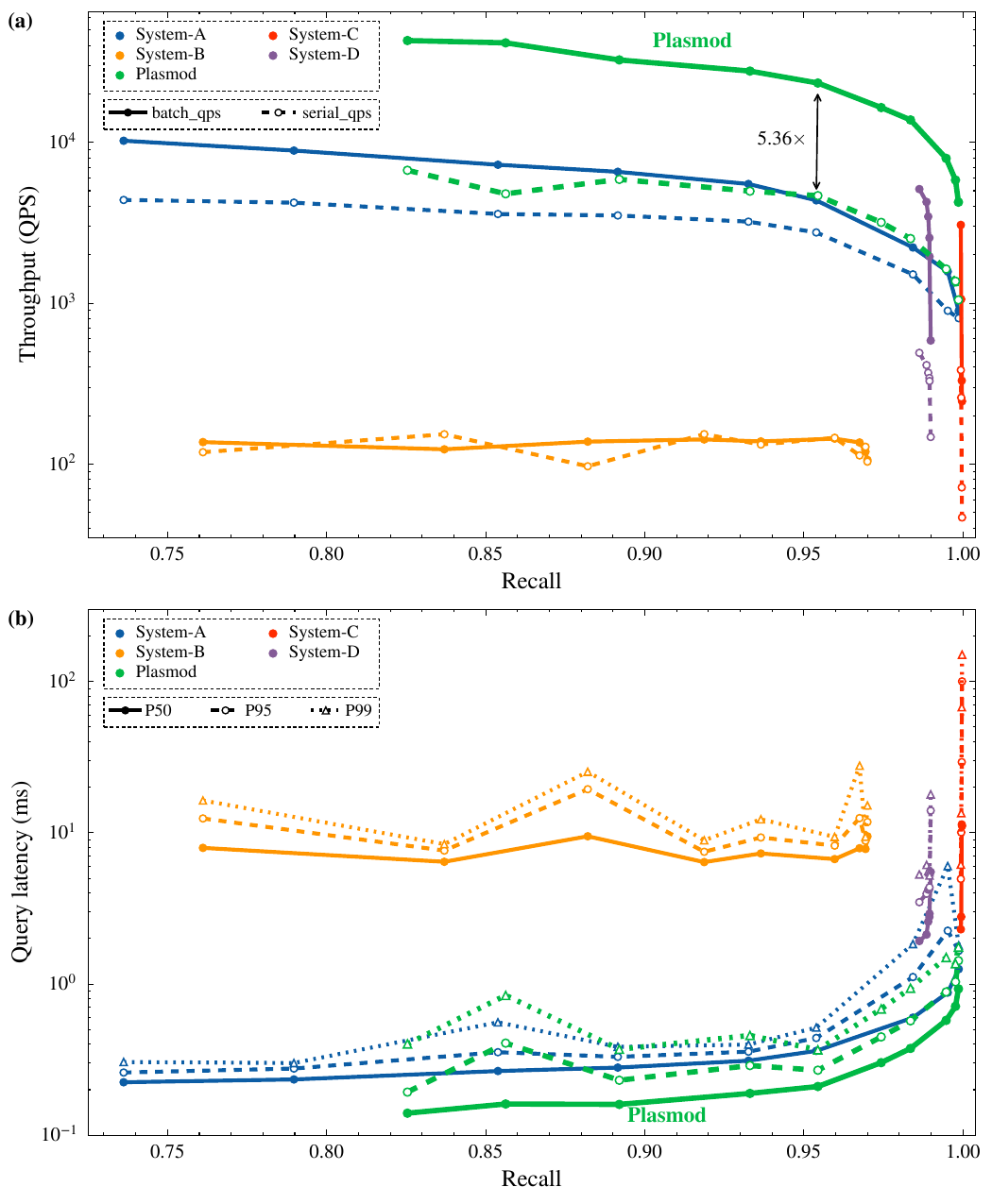}
    \caption{Recall--performance trade-offs on DEEP-10M (10M vectors,
    TopK=10, batch size=500) for the supplied parameter sweep.
    Panel (a) reports batch and serial throughput; panel (b) reports p50,
    p95, and p99 query latency. Colors identify systems, while line styles
    identify metrics within each panel. Both vertical axes are logarithmic.
    The 5.36$\times$ annotation compares measured batch QPS at recall
    0.95441 and 0.95390.}
    \label{fig:deep10m}
    \Description{Vertically stacked plots compare throughput and latency
    against recall for Plasmod and Systems A through D. Plasmod has high
    batch throughput and low median latency in the reported sweep, with
    reduced throughput and increased latency toward high recall.}
\end{figure}

\textbf{DEEP-10M.}
We next examine whether this behavior persists at substantially larger
scale. We evaluate DEEP-10M with 10 million vectors, TopK=10, and a
batch size of 500. Rather than comparing systems at a single parameter
setting, we sweep the available search configurations and compare the
resulting Recall@10--throughput frontiers.
Near Recall@10 of 0.954, Plasmod achieves 23,367.10 batch QPS at recall
0.95441, compared with 4,360.62 QPS for System-A at recall 0.95390,
a 5.36$\times$ ratio. The recall difference is 0.00051; the corresponding
serial throughputs are 4,660.94 and 2,753.79 QPS (1.69$\times$).
Figure~\ref{fig:deep10m}(b) shows the median and tail latency trade-offs.
Plasmod's throughput declines and latency rises toward higher recall,
while the baseline frontiers cover different recall ranges.

\textbf{Batch-oriented optimization.}
Agent and multi-agent runtimes may issue multiple retrieval requests within
one execution step. We evaluate an L2-norm-based query-reordering strategy,
\textit{L2NormSort}, for batch execution. It improves throughput for
small-to-medium batches, particularly on the Plasmod Bridge path, but its
reordering cost can outweigh the benefit for larger batches. The results
favor adaptive use; detailed batch-size sensitivity appears in
Supplementary Section~\ref*{app:retrieval}.

\subsection{Agent-Native Object Ingestion and Visibility}
\label{sec:object-visibility}

We evaluate the ingestion and query visibility of heterogeneous
agent-runtime records, including observations, tool results, memories,
states, artifacts, and relations. For each type, we measure write
throughput, write latency, write-to-visible (W2V) latency, and projection
lag. Plasmod and the System-D-based baseline share observation,
tool-result, and memory workloads; state, artifact, and relation
operations are evaluated for Plasmod only.

\begin{figure}[h]
\centering
\includegraphics[width=\columnwidth]{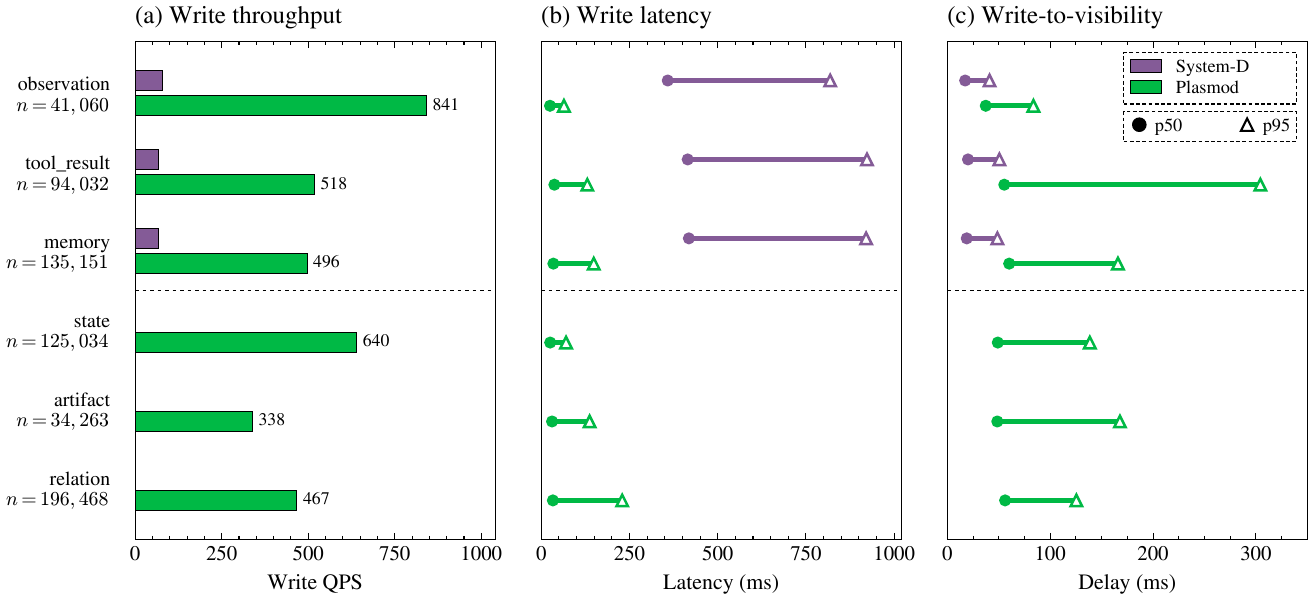}
\caption{Agent-native object ingestion and visibility: (a) write throughput, (b) write latency, and (c) write-to-visible (W2V) delay. Colors distinguish Plasmod and System-D; latency panels report p50 and p95. Object-wise event counts accompany panel (a). Shared object types are observation, tool result, and memory; remaining types are evaluated only for Plasmod.}
\label{fig:agent-object-visibility}
\Description{Three panels compare ingestion throughput, write latency,
and visibility delay across six agent object types, showing the
measured performance of Plasmod and System-D.}
\end{figure}

Figure~\ref{fig:agent-object-visibility}(a) shows that Plasmod achieves
841.28, 517.74, and 496.32 write QPS for observation, tool-result,
and memory records, respectively---10.88$\times$, 7.71$\times$,
and 7.50$\times$ those of System-D. Figure~\ref{fig:agent-object-visibility}(b) shows that Plasmod's
write-latency p95 is 64.37--148.69\,ms for these shared types,
compared with 818.60--922.89\,ms for System-D. Plasmod additionally
supports state, artifact, and relation operations at
338.49--639.84 write QPS, demonstrating its ability to ingest
heterogeneous agent-native objects.
Figure~\ref{fig:agent-object-visibility}(c) reports the W2V latency,
characterizing when event-derived state becomes query-visible.
Plasmod's visibility path includes typed materialization and retrieval
projection maintenance. Measuring both write latency and W2V distinguishes write-side
responsiveness from the availability of derived state to subsequent
agent queries. Projection-lag p95 matches W2V p95 in these
runs, so both metrics are represented by the same series.

\subsection{Freshness under Mixed Write Workloads}
\label{sec:mixed-write-freshness}

We evaluate freshness under mixed writes and event-triggered queries,
complementing the per-type visibility measurements. We replay a mixed
agent-event workload at target offered write rates of 10, 100, and 500
events per second. Each successful event write enqueues one query request;
a single foreground thread dequeues and executes queries sequentially,
waiting when the queue is empty.

We report achieved query QPS, query p50 and p95 latency, W2V p95 latency,
and visibility-lag p95. Because queries are triggered by successful writes,
query arrivals depend on the achieved write rate. Reported query QPS is the
completion rate under this coupled workload, not the maximum throughput of
a saturated query benchmark.
Table~\ref{tab:mixed-write-freshness} shows that Plasmod's query p95 rises
from 13.00 to 24.06\,ms as the target write rate increases from 10 to
500 events/s, while W2V p95 increases from 17.95 to 246.16\,ms. Because queries are event-triggered, higher successful-write rates can
supply more requests; the rise in achieved query QPS must not be interpreted
as increased saturated query capacity. At the measured operating points, Plasmod has
lower query p95 and W2V p95 than System-D across all three target write
rates.
\begin{table*}[t]
\centering
\caption{
Freshness and query behavior under mixed event streams at increasing
offered write rates. Query QPS denotes the achieved query throughput during
each run.
}
\label{tab:mixed-write-freshness}
\scriptsize
\resizebox{0.9\textwidth}{!}{
\begin{tabular}{lrrrrrr}
\toprule
System &
Offered Write Rate (events/s) &
Query QPS &
Query p50 (ms) &
Query p95 (ms) &
W2V p95 (ms) &
Visibility Lag p95 (ms) \\
\midrule

Plasmod &
10 &
9.99 &
1.39 &
13.00 &
17.95 &
19.19 \\

Plasmod &
100 &
17.11 &
1.68 &
21.29 &
204.32 &
215.97 \\

Plasmod &
500 &
75.87 &
1.92 &
24.06 &
246.16 &
255.15 \\

\midrule

System-D &
10 &
2.51 &
39.96 &
40.50 &
280.39 &
280.35 \\

System-D &
100 &
4.05 &
20.12 &
40.32 &
468.08 &
464.54 \\

System-D &
500 &
4.09 &
20.10 &
40.28 &
372.57 &
376.14 \\

\bottomrule
\end{tabular}
}
\end{table*}

These results distinguish query responsiveness from freshness: an agent
may retrieve existing state promptly even when newer event-derived state
takes longer to become query-visible.

\subsection{Performance across Visibility Modes}
\label{sec:visibility-modes}

Plasmod provides three visibility modes---\textit{Strict},
\textit{Bounded Staleness}, and \textit{Eventual}---to support different
state-synchronization and query requirements. We compare the three modes
in terms of query throughput, query tail latency, write-to-visible (W2V)
latency, and visibility lag, with the \textit{Best-effort} mode of System-D
as the baseline.
Table~\ref{tab:visibility-modes} shows similar query QPS across Plasmod's
three modes (4.85--4.92). Strict has slightly higher query p95, W2V p95,
and visibility lag than Bounded Staleness and Eventual, whose measured
performance is close. All three modes show lower query-tail and W2V latency
than System-D's Best-effort mode in this experiment. These measurements
characterize performance under the configured modes; latency alone does
not establish a staleness bound.

\begin{table}[t]
\centering
\caption{
Performance under different visibility modes.
}
\label{tab:visibility-modes}
\scriptsize
\resizebox{\columnwidth}{!}{
\begin{tabular}{llrrrr}
\toprule
System &
Visibility Mode &
Query QPS &
Query p95 (ms) &
W2V p95 (ms) &
Visibility Lag p95 (ms) \\
\midrule

Plasmod &
Strict &
4.92 &
3.35 &
4.57 &
5.04 \\

Plasmod &
Bounded Staleness &
4.87 &
2.33 &
4.08 &
3.54 \\

Plasmod &
Eventual &
4.85 &
2.42 &
4.29 &
3.54 \\

\midrule

System-D &
Best-effort &
4.49 &
39.57 &
43.90 &
43.78 \\

\bottomrule
\end{tabular}
}
\end{table}

\begin{table}[t]
\centering
\caption{
Query latency after dynamic state updates.
}
\label{tab:state-update}
\scriptsize
\resizebox{\columnwidth}{!}{
\begin{tabular}{llrr}
\toprule
System &
Update Type &
Updates &
Avg. Query Latency (ms) \\
\midrule

System-D &
tool result $\rightarrow$ state &
1344 &
1.377 \\

System-D &
artifact update &
1105 &
1.336 \\

\midrule

Plasmod &
tool result $\rightarrow$ state &
1344 &
0.281 \\

Plasmod &
artifact update &
1105 &
0.510 \\

Plasmod &
relation update &
1982 &
0.451 \\

\bottomrule
\end{tabular}
}
\end{table}

\subsection{Dynamic State Maintenance}
\label{sec:state-update}

We evaluate whether state-changing runtime events are reflected in the state
observed by subsequent agent queries. The workload includes state updates
triggered by tool results, artifact updates, and relation updates.

\begin{figure}[!t]
\centering
\includegraphics[width=0.8\columnwidth]{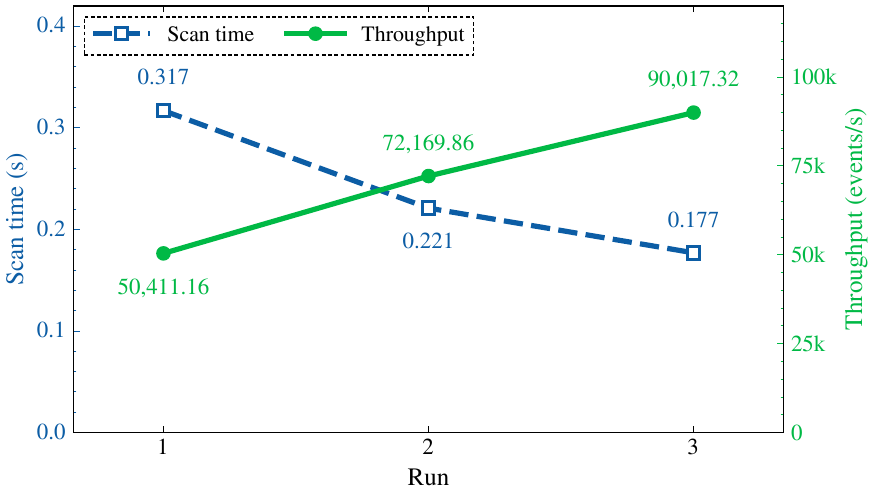}
\caption{Three repeated preview scans over the same file-backed WAL with
15,971 entries. Blue dashed squares show scan time against the left axis;
green solid circles show throughput against the right axis. Labels report
the individual measurements.}
\label{fig:wal-preview}
\Description{Across runs 1 to 3, scan time decreases from 0.317 to 0.177
seconds, while throughput increases from 50,411.16 to 90,017.32 events per second.}
\end{figure}

As shown in Table~\ref{tab:state-update}, Plasmod provides lower state-query
latency than System-D on the shared tool-result and artifact-update workloads.
It also supports direct relation updates. For the evaluated Plasmod update
paths, state hit rate and query accuracy reach 100\%, showing that the
resulting state is accessible without reconstructing it from retrieved
historical records. Figure~\ref{fig:wal-preview} reports the cost of
scanning and normalizing the persistent event log across three runs.
Supplementary Section~\ref*{app:wal-preview} describes the scan procedure.

\subsection{Ablations}
\label{sec:component-ablation}
We ablate five mechanisms: event-log reconstruction, typed canonical
materialization, evidence and provenance, governance, and tiered storage.
Complete results appear in Supplementary Section~\ref*{app:full-ablation}.

\textbf{Event-log reconstruction.}
With the complete file-backed WAL and replay path, Plasmod reconstructs
measured canonical objects, relations, and latest-state targets without
lost events or duplicate objects. Removing durable logging or disabling
replay prevents reconstruction after restart, illustrating the
both mechanisms.

\textbf{Typed canonical materialization.}
Replacing typed canonical materialization with event-only or memory-only
representations reduces materialized entity coverage and removes direct
access to state, artifact, and relation structures. Removing individual
state, artifact, edge, or version projections further reduces the
corresponding representation coverage.

\textbf{Evidence and provenance.}
Removing evidence assembly or relying on vector-only retrieval eliminates
structured evidence. Disabling edge expansion removes relation coverage
while retaining provenance; disabling proof tracing removes the structured
trace while preserving provenance and graph context. Limiting expansion to
one hop reduces the available evidence context. These
isolate complementary roles of provenance, relations, and tracing.

\textbf{Governance.}
The full configuration preserves authorized access while preventing
private-memory leakage and unauthorized retrieval in the evaluated workload.
Removing policy enforcement permits unauthorized retrieval; simplified
metadata-only filtering or removal of sharing contracts impairs authorized
sharing. Quarantine and deletion-propagation ablations affect the
corresponding lifecycle behavior.

\textbf{Tiered storage.}
We evaluate hot, warm, and cold storage, cache capacity, and cross-tier
promotion. Removing tiers changes the hit distribution; increasing hot-cache
capacity shifts accesses from warm to hot storage, while disabling
promotion changes the tiered path's freshness behavior.

\section{Related Work}
\label{sec:related-work}

\textbf{Agent memory and stateful data management.}
Retrieval-augmented generation (RAG) connects external information retrieval
with language-model generation~\cite{lewis2020retrieval}. Generative Agents,
MemoryBank, and Reflexion use stored experiences for reflection, retention,
and feedback-driven improvement~\cite{park2023generative,zhong2023memorybank,shinn2023reflexion}.
MemGPT manages context beyond the immediate window~\cite{packer2023memgpt};
A-MEM and HippoRAG organize linked or graph-based memories~\cite{xu2026mem,gutierrez2024hipporag,gutierrez2025rag};
Self-RAG and RAPTOR refine retrieval use and hierarchical organization~\cite{asai2024self,sarthi2024raptor}.
Voyager and ExpeL reuse learned skills and experiences~\cite{wang2023voyageropenendedembodiedagent,expel}.
At the model and context-processing layer, Transformer-XL, Memorizing
Transformers, RETRO, and Titans develop complementary memory mechanisms~\cite{dai2019transformer,wu2022memorizing,borgeaud2022improving,behrouz2026titans},
while Unlimiformer and LLMLingua address long-input access and compression~\cite{bertsch2023unlimiformer,jiang2023llmlingua}.

Persistent memory infrastructure is closer to Plasmod's setting. Mem0 and
Memory OS organize and update long-lived memories~\cite{chhikara2025mem0,kang2025memory};
MemOS addresses lifecycle, versioning, and governance~\cite{li2025memos};
Zep maintains temporal, source-linked memory graphs~\cite{zep,rasmussen2025zep};
and MIRIX coordinates specialized memory components~\cite{wang2025mirix}.
Recent work frames agent memory as a data-management problem~\cite{li2026data}:
VikingMem uses events to evolve persistent entities~\cite{fu2026vikingmem},
while MemoriesDB explores temporal, semantic, and relational organization~\cite{ward2025memoriesdb}.
Two systems named DB-GPT address language-model-assisted database tasks and
multi-agent data interaction, respectively~\cite{zhou2024db,xue2024demonstration};
related surveys map the broader data-agent landscape~\cite{zhu2025survey,zhou2025survey}.
Plasmod focuses on jointly managing heterogeneous execution objects,
causal event history, versioned canonical state, maintained retrieval views,
and evidence-bearing reads within one database runtime.

\textbf{Vector databases and hybrid retrieval.}
Milvus and Knowhere provide vector data management and indexing
infrastructure~\cite{milvus,knowhere}; the Milvus and Manu papers examine
vector-system design and cloud-native execution~\cite{wang2021milvus,guo2022manu}.
HNSW, product quantization, FAISS, and ScaNN develop search
techniques~\cite{malkov2018efficient,jegou2010product,johnson2019faiss,guo2020accelerating}.
DiskANN, SPANN, Starling, and SymphonyQG address large-scale, disk-aware,
or quantized retrieval~\cite{subramanya2019diskann,chen2021spann,wang2024starling,gou2025symphonyqg}.
Filtered-DiskANN and ACORN support filtered similarity search~\cite{gollapudi2023filtered,patel2024acorn},
while VBASE integrates vector retrieval with relational queries~\cite{zhang2023vbase}.
BM25 and reciprocal rank fusion complement dense retrieval~\cite{robertson2009bm25,cormack2009rrf};
surveys review these techniques~\cite{pan2024survey,comprehensive_survey}.
Plasmod uses retrieval indexes as maintained projections of canonical agent
state, keeping object identity, versions, and provenance independent of the
search representation.

\textbf{Event sourcing, temporal state, and maintained views.}
Event sourcing retains changes for state reconstruction~\cite{fowler2005eventsourcing},
whereas ARIES provides a distinct foundation for WAL-based transaction
recovery~\cite{mohan1992aries}. Temporal database research distinguishes
time dimensions of evolving facts~\cite{snodgrass1985taxonomy}, and
incremental view maintenance and DBToaster study efficient propagation of
source updates to derived results~\cite{gupta1993maintaining,ahmad2012dbtoaster}.
Plasmod applies these principles to agent execution by deriving typed
objects, relations, and versions from retained events, maintaining search
projections, and tracking visibility and reconstruction through WAL positions.

\textbf{Provenance and evidence-bearing queries.}
Why- and where-provenance and provenance semirings formalize how query
results depend on source data~\cite{whyandwhere,provenance_semirings,green2017semiring}.
Surveys cover database and scientific-workflow provenance~\cite{cheney2009provenance,herschel2017survey,simmhan2005provenance};
Trio connects lineage with uncertainty~\cite{aggarwal2009trio},
related work studies security and privacy~\cite{pan2023data}, and
OneProvenance extracts provenance from database query event logs~\cite{psallidas2023oneprovenance}.
Plasmod brings provenance into online agent-state retrieval: candidates are
hydrated into canonical objects and assembled with source events, versions,
relations, and execution traces under applicable access policies.

\textbf{Agent execution and governed collaboration.}
ReAct, Toolformer, and ToolLLM study tool-using agent execution~\cite{yao2022react,schick2023toolformer,qin2024toolllm};
chain-of-thought, Tree of Thoughts, and self-consistency study
reasoning~\cite{wei2022chain,yao2023tree,wang2022self}.
LangChain, MetaGPT, CAMEL, AutoGen, ChatDev,
and AgentVerse coordinate
workflows and communication~\cite{langchain,hong2024metagpt,li2023camel,wu2023autogen,qian2024chatdev,chen2024agentverse},
while multi-agent debate explores iterative exchange~\cite{du2023improving}.
Surveys examine multi-agent collaboration and memory sharing~\cite{tran2025multi,wu2026memory}.
Access-control foundations include role-based permissions, authorization
views, and Zanzibar's consistency-aware authorization~\cite{sandhu1996role,rizvi2004extending,pang2019zanzibar}.
Plasmod complements framework-level coordination by applying object
identity, scope, sharing, and governance semantics to persistent state,
retrieval, and evidence construction, without prescribing reasoning
policies.

\section{Conclusion and Discussion}
\label{sec:conclusion}

We propose Plasmod, an agent-native database that manages this evolving execution context as persistent database state. By retaining causally linked events and deriving typed canonical objects, relations, and versions, Plasmod connects agent history to current state and supports retrieval with inspectable evidence.
The central contribution is a shift from retrieval-centric memory records to an event-derived database abstraction for memory, state, and evidence. At the system level, Plasmod realizes this abstraction through a dual-plane architecture: canonical state remains authoritative, while vector and lexical indexes serve as maintained retrieval projections. Four coordinated execution chains handle ingest, query/evidence, memory lifecycle, and collaboration. The event-to-evidence mechanism links these operations by materializing writes into canonical state and resolving retrieved candidates into policy-filtered evidence containing object, relation, version, provenance, and execution-trace context. Memory policies and retrieval algorithms can therefore evolve without redefining persistent object semantics.

Plasmod addresses the six design requirements that are identified in
Section~\ref{sec:memory-as-state} through a unified
event-derived state model. Durable event logging and explicit causal
references support provenance tracking and reconstruction (\textbf{R1}), while
typed canonical objects, relations, and versions distinguish current
state from historical records (\textbf{R2}). Separating authoritative canonical
state from retrieval projections allows indexes to evolve without
changing underlying object semantics (\textbf{R3}). Hydration and evidence
assembly connect retrieved candidates to their versions, provenance,
and relations under applicable access policies, making query results
inspectable (\textbf{R4}). Lifecycle policies and scope-based governance support
memory evolution and controlled sharing across agents (\textbf{R5}). Finally,
explicit write and visibility stages, together with visibility tracking
and event-log replay, enable freshness monitoring and state recovery
(\textbf{R6}). Together, these mechanisms provide a consistent database
foundation for managing evolving agent memory, state, and evidence,
reducing the need for coordination across separate application-level
stores. An agent can retrieve the current task state together with
its supporting events and versions, rather than infer that state from
similarity-ranked historical memories.

Experiments illustrate that Plasmod combines competitive retrieval performance with efficient ingestion of heterogeneous agent objects, accurate dynamic state access, and low query latency under mixed-write workloads. Ablation studies further validate the roles of event-log reconstruction, typed materialization, evidence construction, governance, and tiered storage. Plasmod provides traceable evidence for retrieved information without guaranteeing its factual correctness. 
Future work will extend Plasmod toward a cloud-native agent database through storage--compute separation, elastic scaling, and distributed multi-tenant deployment, while addressing causal dependencies, state visibility, governance, and recovery in distributed environments.

\raggedbottom
\bibliographystyle{unsrtnat}
\bibliography{references}
\end{document}